\documentclass[12pt,a4paper]{article}

\usepackage{amssymb}
\usepackage{amsmath}
\usepackage{amsthm}
\usepackage{graphicx}

\usepackage{hyperref}
\usepackage{calrsfs}
\usepackage{bclogo}
\usepackage{graphicx}
\usepackage{amsmath}
\usepackage{amsfonts}
\usepackage{amssymb}
\usepackage{booktabs}
\usepackage{tabularx}
\usepackage{epstopdf}
\usepackage{todonotes}
\usepackage[mathscr]{euscript}
\usepackage[ruled,linesnumbered]{algorithm2e}
\usepackage{subcaption}
\usepackage{multicol}
\usepackage{enumerate}
\usepackage{url}
\usepackage{float}
\usepackage{fix-cm}
\usepackage{xwatermark}
\usepackage{arcs}
\usepackage{etoolbox}
\usepackage{epsfig}
\usepackage[T1]{fontenc}
\usepackage{amsthm}
\usepackage{amssymb}
\usepackage{amsmath}
\usepackage{hyperref}
\usepackage{enumerate}
\usepackage{listings}
\usepackage{microtype}
\usepackage{stackengine}
\usepackage{comment}
\usepackage{array}

\newtheorem{theorem}{Theorem}

\newtheorem*{conjecture}{Conjecture}
\newtheorem*{problem}{Open Problem}

\theoremstyle{definition}

\begin{document}

% \title{Solution to Heesch's problem for tiles with generalised matching rules - an explicit construction}

\title{Undecidability of Tiling by Convex Prototiles}

\author{Aleksa D\v{z}uklevski \\
{\small\itshape Department of Applied Mathematics, Faculty of Mathematics and Physics,} \\
{\small\itshape Charles University, Czech Republic} \\[0.4em]
{\small\ttfamily aleksa@kam.mff.cuni.cz}}

\maketitle

\begin{abstract}

In this short note, we prove that the problem of deciding whether a given protoset of convex tiles tiles the plane is undecidable. We achieve this by showing how each set of Wang tiles (and consequently, any Turing machine) can be encoded into a set of convex tiles, with $6$ times as many tiles. While the general undecidability of the Domino problem has long been known, any attempt from the literature of realizing the Wang tiles geometrically has yielded non--convex tiles. Thus adding this additional restriction makes for an interesting variation, and builds upon a rich body of literature on tilings by convex shapes.


\end{abstract}

\maketitle

\section{Introduction}

A tiling of the plane is a countable union of topological disks, called \textit{tiles}, that fills the whole plane, and has no two tiles that overlap. Formally, tiling $\mathscr{T}$ is a collection $\mathscr{T} = \left \{ T_1, T_2, ... \right \}$ of closed topological disks, called tiles, such that:

\begin{itemize}
    \item $\bigcup_i T_i = \mathbb{E}^2$ and
    \item \text{int} $T_i  \ \cap $ \text{int} $T_j = \varnothing$ for $i \neq j.$
\end{itemize}

The set of all the distinct tiles, up to an isometry, that appear in $\mathscr{T}$ is called the \textit{protoset} of the tiling, and its elements the \textit{prototiles}. We will, more generally, refer to any set of tiles as a protoset, and its elements as prototiles. Protoset $\mathscr{P}$ is then said to admit a tiling of the plane if it is a protoset of some tiling. If all the tiles of $\mathscr{P}$ are congruent to some tile $T$, we say that $T$ tiles the plane.

Perhaps the most fundamental question one can ask after being introduced to the notion of tilings is: "\textit{Which tiles tile the plane?}". And while it may seem too daunting of a task to ask for the general description or a list of tiles that tile the plane, this list could be interpreted as an algorithm that would, given a tile as an input, determine in a finite number of steps whether it tiles the plane or not. This is exactly the formulation of the \textit{Domino problem}, which is still open for single tiles. However, restricting one's attention to a specific subset of all tiles that we can consider (or indeed, variations of the problem that can be asked) gives fruitful results \cite{https://doi.org/10.48550/arxiv.2506.11628, https://doi.org/10.4230/lipics.socg.2025.39, https://doi.org/10.48550/arxiv.2610.12392,wijshoff1984arbitrary}. Most natural such class, and the one whose exploration goes probably even back to antiquity, but at least to more than $100$ years ago by Reinhardt \cite{reinhardt1918zerlegung}, is the family of \textit{convex} tiles.

Recall that a shape $P$ is convex if for any two points $p,q \in P$ the whole segment $pq$ is included in $P.$ Classification of convex tiles that tile the plane is a problem of great interest and rich history in the tiling community. It is an easy exercise to see that every triangle and quadrilateral tile the plane. Skipping over pentagons for now, Reinhardt was the first to show, in his PhD thesis \cite{reinhardt1918zerlegung}, that there are only $3$ types of convex hexagons that tile the plane. Kershner and Bollob\' as later both discovered this theorem independently \cite{bollobas1963filling, Kershner1968}.

Gr\" unbaum and Shephard, and independently Niven \cite{Grnbaum1977, Niven1978}, showed that no convex polygon with at least $7$ sides tiles the plane, leaving open only the classification of convex pentagons that tile the plane.

Reinhardt, in the same thesis, exhibited $5$ families of pentagons that tile, and later Kershner found $3$ more. Kershner, in fact, claimed that the list was exhaustive, but was proven incorrect: his paper garnered wider attention after Martin Gardner published a popularization column in \textit{Scientific American} about it \cite{Gardner1975}, which motivated amateur mathematicians to tackle the problem. Two were indeed successful in making a real contribution -- the first was a computer scientist called Richard James, who discovered a new class of tiling pentagons, while more impressive were the discoveries of Marjorie Rice. She was a household wife with little to no mathematical background, who was keen on tackling puzzles and reading Gardner's columns. She managed to discover four new families of convex pentagons that tile the plane, and showed considerable effort towards completing the classification \cite{Schattschneider1978, Schattschneider2018} \footnote{Staying on the topic of amateur mathematicians coming up with new discoveries in the field of tilings, worthy of mention is also Joane Taylor, who discovered a monotile that, together with some matching rules, or equivalently, disconnected pieces, forced nonperiodicity to its tilings of the plane \cite{Socolar2011}. Greater still is the discovery of Dave Smith, who discovered the aperiodic \textit{hat} monotile \cite{Smith2024}. The visual appeal of the field, as well as our intuitive capacity to reason geometrically, together with the intricacy of questions, and their easy--to--understand formulations, are probably to some extent to be thanked for these discoveries. Another contributor is the fact that due to the publish--or--perish culture in academia, many researchers find themselves with scarce time to "play around" with the shapes and just try things out, with little to no guarantee of it ever being fruitful, ultimately leaving some low--hanging fruit for the "amateur" mathematicians. However, their contributions are far from amateur, sometimes requiring serious insights and understanding of the matter, and are on par (and with some cases far exceeding that of) the results of real researchers in the field, and should, as such, be highly regarded, and not looked at derogatorily as work of "amateurs".}. Stein found the $14^{th}$ family of convex pentagons \cite{Stein1985}, and recently Mann, McLoud--Mann and Von Derau \cite{Mann2017} found the $15^{th}$ family of convex pentagons that tile. Rao published a preprint \cite{rao2017exhaustive} showing the exhaustiveness of this list (using computer help), and while the paper has not yet been peer--reviewed, the list is widely considered to be exhaustive. The descriptions of these tiling families are such that they dictate some equalities on the values of the inner angles and lengths of the sides of the tiles.

Going back now to the general Domino problem, we note that the problem has been solved by Berger in full generality \cite{Berger1966}: that is to say, he proved that there is no algorithm that would decide if a given set of tiles tiles the plane or not. The general proof strategy of Berger was to simulate the working of an arbitrary Turing machine $\mathcal{T}$ with a set of so--called \textit{Wang tiles}. Wang was in fact the first to formally state the Domino problem \cite{wang1961proving} in the form stated above, and asked whether deciding if a given set of Wang tiles tiles the plane or not is possible. We recall that a Wang tile is a unit square that has all four of its edges colored; see Figure\ref{wanggeom}. Matching rules are given between the colors, with the rule being that two tiles can meet only if the abutting sides of the tiles have the same color. Tiles are not allowed to be rotated or mirrored, and can only be translated so at to create the regular tiling by squares, when all the colors have been neglected.

The way Berger showed the undecidability of the Domino problem was that he encoded the behaviour of the Turing machine in the tile set. In particular, for any Turing machine $\mathcal{T},$ he constructs a protoset $\mathscr{W}_{\mathcal{T}}$ that tiles the plane if and only if $\mathcal{T}$ never halts. Thus, the problem of deciding the tileability is reduced to the Halting problem, which is known to be undecidable.

Any set of Wang tiles can be realized geometrically, meaning that the tiles can be transformed so that they no longer have edges colored, but are simple geometric shapes. See Figure \ref{wanggeom} for an example. However, the most common approach to doing so is to add bumps and nicks (protrusions and indentations) to the sides of the tile, which necessarily makes the tiles non--convex (indeed, consider two points sufficiently close to the two endpoints of an edge which is being transformed by the addition of a nick). In fact, many instances of constructions in the literature (in unrelated problems) make use of bumps and nicks, since they present the means by which one can dictate the tiles to behave in the desired manner. However, restricting to convex tiles makes the problem considerably harder.

In this note we follow this line of research and show that any Turing machine can be simulated by a suitable set of convex prototiles. As a consequence, we show that the Domino problem is undecidable for sets of convex tiles. We note that Robinson announced in \cite{Robinson1971} a similar statement on the undecidability of tiling by convex tiles, in which he claims to have altered Berger's proof using only convex pentagons and hexagons. However, no proof was ever published nor any idea behind it elaborated in the literature. We, on the other hand, independently discovered the same theorem and give the full details of the proof below.

Similar research has been done by Gr\" unbaum and Shephard, Danzer, and Ammann, who proved the existence of $6, 9$ and $3$ convex prototiles, respectively, which tile the plane in exactly the same way as the Penrose tiles \cite{grunbaum1987tilings}. Recently, D\v zuklevski showed \cite{https://doi.org/10.48550/arxiv.2507.20867} how a construction of Schmitt of a protoset of two tiles that tiles the plane in $\aleph_0$ many ways can be realized by a set of $6$ convex prototiles.

$\mathbf{Remark.}$ We note that during the finalization of the paper we realized how a construction of Gr\" unbaum and Shephard (used for a different purpose) can be used to yield the same theorem with only $4$ times as many convex tiles as in the starting Wang protoset. The dissection is the only thing borrowed from their construction, but an elaboration on the behaviour of the tile set is still needed. However, we stick to the exhibited proof since it introduces a novel approach of forcing a certain number of tiles around a vertex, and since in our construction tilings are edge--to--edge, i.e. slightly more well behaved. See Figure \ref{gs} for a decomposition of a Wang tile into a set of $4$ convex pentagons that is behind this construction.

$\mathbf{AI \ disclosure.}$ No AI was used at any point during the preparation of this article.

\section{Proof of the Main Theorem}

What we will prove is that for any set of Wang tiles $\mathscr{W}_n$, there is a set of convex tiles that "behaves in exactly the same way". What we mean by this is that to any tiling of this protoset corresponds a tiling by $\mathscr{W}_n$ and vise versa. This ultimately proves the desired undecidability.

\begin{theorem}\label{teoremaTM}
    For any set of Wang tiles $\mathscr{W}_n$, there exists a set of convex tiles $\mathscr{C}(\mathscr{W}_n)$ such that in any tiling by $\mathscr{C}(\mathscr{W}_n)$ tiles can be grouped into clusters that behave in exactly the same way as the original Wang protoset. The grouping of the tiles is such that each tile is included in exactly one cluster. What's more, to any tiling by $\mathscr{W}_n$ corresponds a tiling by $\mathscr{C}(\mathscr{W}_n)$.
\end{theorem}

\begin{figure}
    \centering
    \includegraphics[width=\linewidth]{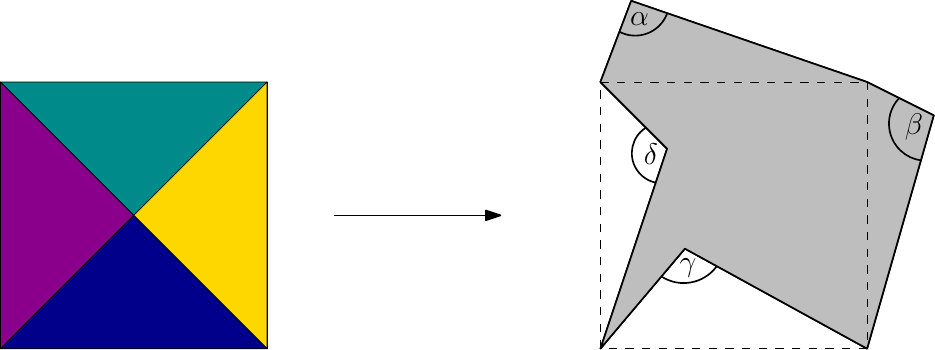}
    \caption{Realizing a Wang tile geometrically. Top and right side are transformed into bumps, while the bottom and left sides are transformed into nicks.}
    \label{wanggeom}
\end{figure}

\begin{figure}
    \centering
    \includegraphics[width=0.5\linewidth]{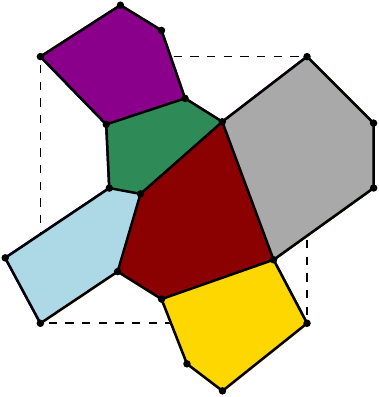}
    \caption{Dissection of a geometric Wang tile into a set of $6$ convex pentagons.}
    \label{obojena}
\end{figure}

\begin{figure}
    \centering
    \includegraphics[width=0.4\linewidth]{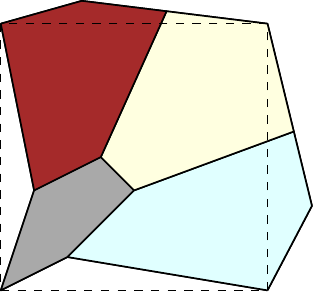}
    \caption{A dissection which leads to a smaller protoset of convex tiles.}
    \label{gs}
\end{figure}

To show this correspondence, we proceed in several steps. The first step is to realize any given Wang tile geometrically. What this means is that we represent the Wang tile as a purely geometric shape, without any colors on the edges. To that end, we note that since Wang tiles are allowed only to be translated and not rotated or flipped, the top of a tile will always be met by a bottom and any left side by some right side, and vise versa. Thus, we can represent the color--matching constraints of top and bottom edges as a bump on the top side and a matching nick on the bottom side. Likewise, we add a bump on the right side and a nick on the left side of any tile, c.f. Figure \ref{wanggeom}. In the process, we make sure that the bumps and nicks are asymmetric to prohibit any reflection of the tiles. Note also that we have to be careful when constructing a protoset of convex tiles, not to include any tile that tiles the plane on its own. Thus, we cannot have any triangles or quadrilaterals, nor any pentagons or hexagons from the tiling families. In fact, using just a simple bump and nick as shown in Figure \ref{wanggeom}, we were unable to dissect the polygon into convex $(5+)$--gons and thus resorted to making the shape of bumps and nicks slightly more elaborate, as shown in Figure \ref{obojena}. \footnote{Such a dissection is, in fact, possible, as shown in Figure \ref{gs}. The dissection is, however, not edge--to--edge, which is what we were aiming for in our construction.} The final shape can scarcely be looked at as a bump or a nick, but rather a combination of both, but we find the intuition behind the construction valuable and proceed to refer to them in this manner. More precisely, the bumps and nicks adjoined to the lateral sides have two protruding vertices, and only one intruding vertex, whereas the ones corresponding to the horizontal sides have two protruding and two intruding vertices; see Figure \ref{obojena}. Each colored side will get a unique bump and nick, while we will specify the exact construction later.

For each Wang tile from $\mathscr{W}_n$, we divide the obtained polygon into $6$ convex polygons in a way shown in Figure \ref{obojena}, and take all the distinct tiles present in these dissections to comprise our protoset $\mathscr{C}(\mathscr{W}_n)$. In this process, we have to be careful to make all the inner angles bigger than $60^{\circ}$. This is indeed satisfied for the shown dissection, and we will obtain dissections of all the other tiles by slightly perturbing the vertices of the tiles from this one, so that this property will remain, but more on that later. 

% Each tile will thus be divided into a set of $6$ convex prototiles. For easier exposition, we will refer to each tile from the dissection of a particular modified Wang tile by its color: thus each tile will be divided into a red, green, purple, blue, yellow, and gray (not all of them unique, but we touch upon this later).

In specifying this dissection, we want the final protoset to have the following properties:

\begin{itemize}
    \item There is no solution to the equation $\sum \alpha_i = 180^{\circ}$ among the inner angles of the protoset; and

    \item Except for the edges that are shared in the dissection, no other pairs of edges have the same length. In particular, each tile has all the edges of distinct length.
\end{itemize}

\begin{figure}
    \centering
    \includegraphics[width=0.5\linewidth]{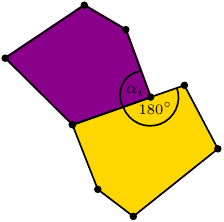}
    \caption{Two sides of distinct lengths cannot touch.}
    \label{duzine}
\end{figure}

A consequence of the first property is that no two edges of distinct lengths can touch each other: indeed, the shorter one would be touching some inner point of the longer one, and the angle of $180^{\circ} - \alpha_i$ degrees around that vertex would have to be surrounded by the inner angles of other tiles, which is impossible; see Figure \ref{duzine}. Note also that since all inner angles are larger than $60^{\circ}$, we cannot have $3$ tiles sum up to $180^{\circ}$; consequently, it is enough that we ensure that no two inner angles sum up to $180^{\circ}$.

Our ultimate goal is to show that there is a bijection between the tilings by $\mathscr{W}_n$ and our protoset. One direction of this is easy: from a tiling by $\mathscr{W}_n$ we can easily construct a tiling by convex prototiles by modifying the Wang tiles as described and performing the described dissection. The other direction, i.e., to show that from each tiling by the convex protoset we can construct a tiling by $\mathscr{W}_n$, is a bit more involved. We show this by showing that in any tiling by $\mathscr{C}(\mathscr{W}_n)$ we can group tiles in a unique way such that each group of tiles corresponds to a dissection of some Wang tile from $\mathscr{W}_n$ with sides parallel to the coordinate axes.

The first step in showing this is to show that the appropriate sides of the tiles will be met by the appropriate tiles in proper orientations.

To formalize this notion, we divide each Wang tile into its own set of $6$ convex tiles, each of which will be called according to its color. Each tile will have its edges labeled according to the color that they are touching in Figure \ref{obojena}. Hence, for instance, edges of the red tile will be called green, gray, yellow, purple and blue, in that order, cyclically in the clockwise direction. We note here that not all the edges in the Figure are touched by another tile, but it can be easily discerned what the adequate color should be -- imagine another group of convex tiles being placed next to this tile, with the same coloring of tiles. What we want to show is that the names of the edges must match exactly the colors of the tiles they are touching, and exactly in that orientation (meaning that, for instance, it is not possible for a red tile to touch a green tile over its green edge, with the green tile being flipped with respect to the placement shown in Figure \ref{obojena}).
Note, before continuing, that some of the tiles will be shared between the dissections of the different Wang tiles. For example, the blue tile from Figure \ref{obojena} will be present in the dissections of all Wang tiles that have those two colors as the bottom and left ones. We shall touch on this later, but an inevitable consequence is that some of the tiles will share edge--lengths. However, in this way, each edge--length will be shared among tiles of exactly two color classes (meaning that, while the red tile from Figure \ref{obojena} is not the only other tile, besides the blue one, that will have an edge of that length, all the other tiles with this property will be red tiles, and all will have exactly the appropriate edge of this length -- i.e. their blue edge). Thus, as discussed, since only the sides of equal lengths can touch each other, we have that tiles of certain color touch the side of that same color of the other tile. What remains to be proven is that each tile is touching each other in the correct orientation, i.e. that it is not flipped.

The last claim we argue by a case analysis, showing that for each pair of edges between colored tiles, the correct orientation is forced. We go over each pair of edges and suppose the contrary: we fix the tile of one color (meaning that the tile appears in the orientation shown in Figure \ref{obojena}) and assume that some tile of the other color is touching it over that edge, but is flipped. The way we then achieve a contradiction is to show that this would force at least $6$ tiles to be present around a vertex, which is not possible, since all the inner angles are bigger than $60^{\circ}$.

To recapitulate, until now we have shown that each pair of tiles has to touch each other by the appropriate edge (e.g. red touches the yellow by its yellow edge), but we have to show that the tiles are oriented in the proper way as well. The following case analysis establishes exactly that. For each pair of tiles, we focus on the edge between them, fix the orientation of one tile and assume the other tile is in the other orientation. Then we focus on a particular vertex of that edge (w.r.t. the colors from Figure \ref{obojena}, and looking at that particular vertex in the fixed tile) and show in which direction around it which tiles are forced, ultimately showing that in each case we force at least $6$ tiles. The sequences of the forced tiles are obtained by following which edges can meet each other, and always considering those that are incident to the vertex we are considering. For example, in the first case -- the red--yellow edge -- we have that in the clockwise direction, a purple tile has to be followed by a red or a green tile. This is so since the purple tile has to be adjacent to the purple edge of the yellow tile, and can either be flipped or properly oriented, which leads to these two possibilities.

We examine all $15$ cases in a similar manner:

$\mathbf{1. \, \  red - yellow}$ edge: fix yellow tile, and look at the vertex between red, yellow and purple tiles from Figure \ref{obojena}.
\\
$\circlearrowright$: purple, red/green,
\\
$\circlearrowleft$: yellow, red, gray, blue/yellow.

Thus we have at least $6$ tiles around this vertex, which gives us a contradiction.

$\mathbf{2. \, \  red - gray}$ edge: fix the gray tile, and look at the vertex between green, red, gray and yellow tiles from Figure \ref{obojena}.
\\
$\circlearrowright$: gray, red, yellow, blue/purple,
\\
$\circlearrowleft$: yellow, green/blue

The last two tiles from both rows cannot be the same blue tile, since then it would be touching two yellow tiles, whereas a blue tile can only touch a yellow tile along one edge.  Thus we have at least $6$ tiles around this vertex, which gives us a contradiction.

$\mathbf{3. \, \  red - green}$ edge: fix the green tile, and look at the vertex between red, green, yellow and gray tiles from Figure \ref{obojena}.
\\
$\circlearrowright$: green, yellow, purple/gray;
\\
$\circlearrowleft$: red, blue, green/purple.

The last two tiles in each row cannot be the same purple tile since the top purple tile forces a green or red tile adjacent to it. Thus we have at least $6$ tiles around this vertex, which gives us a contradiction.

$\mathbf{4. \, \  red - blue}$ edge: fix the blue tile, and look at the vertex between red, blue and green tiles from Figure \ref{obojena}.
\\
$\circlearrowright$: green, red/gray,
\\
$\circlearrowleft$: blue, red, purple, blue/yellow.

Thus we have at least $6$ tiles around this vertex, which gives us a contradiction.

$\mathbf{5. \, \  red - purple}$ edge: fix the purple tile, and look at the vertex between purple, red and yellow tiles from Figure \ref{obojena}.
\\
$\circlearrowright$: purple, red, blue, purple/green,
\\
$\circlearrowleft$: yellow, red/green

The two green tiles at the end of each row cannot be the same, since the lower one can be adjacent only to a red or purple tile around this vertex. Thus we have at least $6$ tiles around this vertex, which gives us a contradiction.

$\mathbf{6. \, \  blue - green}$ edge: fix the green tile, and look at the vertex between green, blue and gray tiles from Figure \ref{obojena}.
\\
$\circlearrowright$: green, blue, red, green/purple,
\\
$\circlearrowleft$: gray, purple/blue.

The last two purple tiles in each row cannot be the same since the upper one forces blue or yellow tiles to be adjacent. Thus we have at least $6$ tiles around this vertex, which gives us a contradiction.

$\mathbf{7. \, \  blue - gray}$ edge: fix the gray tile, and look at the vertex between gray, green and blue tiles from Figure \ref{obojena}.
\\
$\circlearrowright$: green, purple/blue,
\\
$\circlearrowleft$: gray, blue, yellow, red/gray.

Thus we have at least $6$ tiles around this vertex, which gives us a contradiction.

$\mathbf{8. \, \  blue - yellow}$ edge: fix the yellow tile, and look at the vertex between blue, yellow, red and gray tiles from Figure \ref{obojena}.
\\
$\circlearrowright$: yellow, red, purple/gray,
\\
$\circlearrowleft$: blue, purple, gray/red.

The last two gray tiles in each row cannot be the same since the upper one forces blue or yellow tiles to be adjacent. Thus we have at least $6$ tiles around this vertex, which gives us a contradiction.

$\mathbf{9. \, \  blue - purple}$ edge: fix the purple tile, and look at the vertex between purple, blue and red tiles from Figure \ref{obojena}.
\\
$\circlearrowright$: blue, yellow, red/gray,
\\
$\circlearrowleft$: purple, red, blue/yellow.
 
Thus we have at least $6$ tiles around this vertex, which gives us a contradiction.

$\mathbf{10. \, \  green - gray}$ edge: fix the gray tile, and look at the vertex between gray, purple and green tiles from Figure \ref{obojena}.
\\
$\circlearrowright$: gray, purple, blue/green,
\\
$\circlearrowleft$: green, blue, gray/red.
 
Thus we have at least $6$ tiles around this vertex, which gives us a contradiction.

$\mathbf{11. \, \  green - purple}$ edge: fix the purple tile, and look at the vertex between green, purple and yellow tiles from Figure \ref{obojena}.
\\
$\circlearrowright$: yellow, green/red
\\
$\circlearrowleft$: purple, green, gray, purple/blue.
 
Thus we have at least $6$ tiles around this vertex, which gives us a contradiction.

$\mathbf{12. \, \  green - yellow}$ edge: fix the yellow tile, and look at the vertex between yellow, green and purple tiles from Figure \ref{obojena}.
\\
$\circlearrowright$: yellow, green, red, blue/gray,
\\
$\circlearrowleft$: purple, green/red.
 
Thus we have at least $6$ tiles around this vertex, which gives us a contradiction.

$\mathbf{13. \, \  purple - gray}$ edge: fix the purple tile, and look at the vertex between purple, gray, yellow and blue tiles from Figure \ref{obojena}.
\\
$\circlearrowright$: purple, gray, green, purple/blue;
\\
$\circlearrowleft$: blue, yellow/red.
 
Thus we have at least $6$ tiles around this vertex, which gives us a contradiction.

$\mathbf{14. \, \  purple - yellow}$ edge: fix the yellow tile, and look at the vertex between yellow, purple and green tiles from Figure \ref{obojena}.
\\
$\circlearrowright$: green, purple/red
\\
$\circlearrowleft$: yellow, purple, red, blue/yellow.
 
Thus we have at least $6$ tiles around this vertex, which gives us a contradiction.

$\mathbf{15. \, \  gray - yellow}$ edge: fix the gray tile, and look at the vertex between gray, red, green and yellow tiles from Figure \ref{obojena}.
\\
$\circlearrowright$: red, green/yellow,
\\
$\circlearrowleft$: gray, yellow, blue, gray/purple.
 
Thus we have at least $6$ tiles around this vertex, which gives us a contradiction.

This finishes the case analysis, and shows that the tiles have to be properly oriented and abutting to other tiles along the adequate edges.

Notice, however, that by this argument, we have only argued for the adjacency and the positioning of the tiles from specific color classes. We in fact require a somewhat stronger statement -- that the tiles present in the cluster associated to each tile from the tiling will belong to a dissection of a single Wang tile from $\mathscr{W}_n$.

To show this, we examine in which ways each tile influences the formation of the whole cluster. Note here that none of the tiles will force the formation of the cluster uniquely. For example, blue tiles correspond to the border between the left and bottom colors of the Wang tile, and any particular blue tile will be present in the encoding of all the tiles that have those two colors as the left and bottom ones. Below we analyze how each tile can be fully surrounded. Any blue tile forces the green and red tiles through its edge--lengths (properly oriented, as established). The green tile, in its edge--lengths, encodes the color of the upper color of the original Wang tile -- indeed, the lengths of each intrusion on that side will be made unique. Thus, choosing some green tile will force the top side of the Wang tile to be fixed. The green then, in turn, forces the purple tile uniquely. The red tile, as was the case with the green, has some freedom of choice -- i.e., there could be several red tiles that could be placed at this position, without any one of them being forced. However, once the identity of the red tile is chosen (and a red tile must be placed at that position as discussed previously), it encodes the color of the remaining right side of the original Wang tile -- indeed, the vertex that corresponds to the indentation of that bump encodes the color of that side, and will be made unique for each color. Then the red uniquely determines the yellow and gray tiles. Thus, we have uniquely determined a Wang tile from $\mathscr{W}_n$ that corresponds to this cluster.

The argument is similar when we start from the green or purple tiles. Likewise, if we start with a yellow tile (meaning that we want to see how it has to be surrounded), the identity of the red tile determines the top color (by the upper vertex), and the gray tile is uniquely determined. The red tile forces the placement of the green tile and once its identity is chosen, it forces the blue and purple tiles, again determining the whole tile. If we start from the red tile, the argument is identical, and the gray tile yields to an analogous argument.

What remains to be proven is that we can indeed dissect each Wang tile in the described way. To achieve this, we start with the dissection of Figure \ref{obojena} and modify it for each subsequent Wang tile. The way the dissection in the Figure was obtained is by successively choosing the vertices of tiles, where in each step we make sure that the angles of the new convex tile avoid all the values $180^{\circ} -  \alpha_i$ for inner angles $\alpha_i$. This is a finite set of obstructions, whereas our moving of a point gives continuum many options, so we can always choose appropriate angles. The angles in the Figure are all larger than $60^{\circ}$, and the lengths of the edges can be tweaked ever so slightly in sufficiently small neighbourhoods around the vertices, so that no two non--abutting edges are of the same length, and so that the previous restrictions are still satisfied. Our two requirements -- of no equal sides in any pentagon, and no two supplementary angles, are enough to guarantee that no pentagon will tile on its own -- indeed, all the families have some two edges of the same length, or two supplementary angles \cite{Mann2017}. The rest of dissections of $\mathscr{W}_n$ we construct by copying the dissection of the first tile, and again moving the vertices (all except the ones at the corners of a square) slightly so that we achieve unique lengths and maintain the angle inequalities, now with respect to the whole previous set of angles. We proceed in this fashion until all the tiles have been dissected.

This ultimately proves Theorem \ref{teoremaTM}, and, relying on the undecidability of the Domino problem \cite{Berger1966}, as a direct consequence, we get the following:

\begin{theorem}\label{glavna}
    The Domino problem is undecidable for protosets of convex tiles. That is, there is no algorithm which will decide if a given set of convex tiles tiles the plane or not.
\end{theorem}

\section{Conclusion and Open Problems}

\subsection{Calculating with tiles}

In Theorem \ref{teoremaTM}, we have shown that any Turing machine can be simulated by a suitable set of convex prototiles. This phenomena, while not novel in the sense of simulating Turing machines by tiles, is especially interesting to us in this setting due to the additional restriction of convexity of tiles. What we find especially fascinating is that usually when forcing a certain structure to emerge in the behaviour of a tile set, one relies on a use of distinct types of bumps and nicks that match each other, and that essentially dictate matching rules between certain edges. However, bumps and nicks necessarily break the convexity of the underlying tile (if it were convex to begin with). Thus the restriction to considering convex tiles is of particular interest in these kinds of problems. I find it especially magical that using only the edge lengths and the sides of the inner angles, arbitrarily complex behaviour can be forced by convex tiles.

As an example, there exists a Turing machine that computes all the digits of $\pi$ when initiated on a blank tape. It can be translated to a set of Wang tiles (following, for instance, Robinson \cite{Robinson1971}), which we can encode in a finite set of convex tiles as described. And the only way that this protoset can tile the plane, is in such a way that we can essentially "read out" from the tiling the digits of $\pi$. I somehow find this truly beautiful and magical.

\subsection{Connection to Heesch's problem}

An interesting relation exists between the Domino problem and some other problems in tiling theory, such as the Heesch's problem. Heesch's problem, loosely speaking, asks what is the largest number of layers one can create around a given tile, and is introduced as some sort of a measure as to how far towards a tiling a given tile can progress. The definition also extends to protosets. For more on Heesch's problem see e.g. Section $2$ of \cite{https://doi.org/10.48550/arxiv.2610.02579}.

As mentioned in the Introduction, no convex polygon with at least $7$ sides tiles the plane, and the famous Extension theorem of Gr\"unbaum and Shephard \cite{grunbaum1987tilings} asserts that this means it has a finite Heesch number. Thus a natural question was considered by Agaoka, Kaplan, Standke $\&$ Thomas, and Sugimoto \cite{agaoka2005example, kaplan2017heesch3, standke_eigenartige_parkette, https://doi.org/10.48550/arxiv.1802.00119}, who constructed convex $n$--gons for any value of $n$ with Heesch number $1$. See \cite{kaplan2017heesch3} for a detailed overview of these results.

Complementing these results is a wonderful conjecture by Casey Mann:

\begin{conjecture}[Mann, 2016, \cite{MannPrez}]
    Any convex tile with at least $7$ sides has a Heesch number of $0$ or $1.$
\end{conjecture}

Sadly, so far no results have been obtained in this direction. The conjecture is a strengthening of the aforementioned theorem that no convex tile with at least $7$ edges tiles the plane: not only can you not tile the plane, but you cannot make even $2$ layers around it!

Undecidability of the Domino problem in this direction has an interesting implication. The implication that the undecidability of the Domino problem in a certain setting implies the existence of protosets with arbitrarily large Heesch numbers in that setting has long been known (see \cite{goodman-strauss2000open, goodmanstrauss2010cant}). Thus the undecidability of the Domino problem for protosets of convex prototiles implies the existence of sets of convex prototiles with arbitrarily large Heesch numbers. However, we give no upper bound on the number of tiles present in our protoset, and thus these protosets could have linearly many prototiles with respect to their Heesch number (which is easily constructed even without this theorem, but using some of the same techniques). However, showing the undecidability for a fixed size of the protoset would be of greater interest, since it would imply the existence of protosets of convex tiles in which no tile could be surrounded $n+1$ times, and yet in which some of them could be surrounded $n$ times.

Proofs of undecidability with a constant number of tiles are known \cite{https://doi.org/10.48550/arxiv.2506.11628, https://doi.org/10.4230/lipics.socg.2025.39}, but it is customary that the complexity of the Turing machine the protoset is simulating shows itself in the tiles being more complicated. Thus, dividing them into convex tiles in the described manner would result in an arbitrarily large size of the protoset. And indeed, intuitively speaking, if we somehow want to encode protosets of ever greater complexity (this being an intuitive notion in this discussion), into a finite set of convex tiles, that complexity would have to be shown somewhere, and we believe that thus more complicated patterns among the edge lengths and angle restrictions would be needed. It may chance that this is not possible to achieve, i.e. that the Domino problem is decidable for prototiles of a fixed size, or maybe that up to some cardinality $k$ it is decidable but afterwards not. In a recent paper Yang and Zhang \cite{https://doi.org/10.48550/arxiv.2506.12726} asked the very same question, which we repeat here:

\begin{problem}
Is the Domino problem decidable for sets of convex tiles with a finite, fixed, size?    
\end{problem}

\section{Acknowledgements}
My gratitude goes to Prague architects and designers from the last century who decided to use convex tiles for the walls along certain tram tracks. Especially for their placement of tiles in horizontal rows, which reminded me of rows in tilings by Wang tiles and motivated me to ponder about this question.

This work was supported by grant GA\v{C}R 23-04949X, GAUK grant SVV--2025--2608/22 and by the
Visegrad Fund.

\bibliographystyle{abbrv}
\bibliography{bibliography}

\end{document}